\documentclass[journal]{IEEEtran}

\usepackage{cite}
\usepackage{amsmath,amssymb,amsfonts}
\usepackage{graphicx}
\usepackage{booktabs}
\usepackage{multirow}
\usepackage{algorithm}
\usepackage{algpseudocode}
\usepackage{xcolor}
\usepackage{siunitx}
\usepackage{url}
\usepackage{tikz}
\usepackage[hidelinks]{hyperref} 
\usepackage{orcidlink}
\usetikzlibrary{positioning,arrows.meta}

\newtheorem{proposition}{Proposition}

\newif\ifdraft
\drafttrue

\ifdraft

\else

\fi

\ifdraft

  \newcommand{\budget}[1]{\marginpar{\scriptsize\textcolor{gray}{budget #1\,p}}}
\else

  \newcommand{\budget}[1]{}
\fi

\newcommand{\Ctwo}{C2D}
\newcommand{\DHDE}{DHDE}
\newcommand{\VHR}{\mathrm{VHR}}
\newcommand{\Exc}{\mathrm{E}}

\newcommand{\Sites}{\mathcal{S}}           
\newcommand{\occ}{n}                        
\newcommand{\arr}{a}                        
\newcommand{\dep}{d}                        
\newcommand{\cov}{\kappa}                   
\newcommand{\integ}{I}                      
\newcommand{\safecap}{c}                    
\newcommand{\area}{A}                       
\newcommand{\rhomax}{\rho_{\max}}           

\newcommand{\pos}[1]{\left(#1\right)^{+}}   

\begin{document}

\title{Safe Crowd Redistribution Decisions from IoT People Counts with Integrity
Monitoring and Guarded LLM Agents}

\author{%
  Aeshah Alsughayyir \,\orcidlink{0000-0003-3710-7103}, Amil Khanzada \,\orcidlink{0000-0002-7065-5390}, and Ahmad Showail  \,\orcidlink{0000-0001-6026-9739}
  \thanks{Manuscript received Month Day, Year; revised Month Day, Year.}%
  \thanks{Aeshah Alsughayyir is with the Department of Computer Science, Taibah University, Madinah, Saudi Arabia.}%
  \thanks{Amil Khanzada is with Regional Revitalization
Headquarters, University of Fukui, Fukui, Japan.}%
  \thanks{Ahmad Showail is with the Department of Computer Engineering, Taibah University, Madinah, Saudi Arabia.}%
}

\markboth{IEEE Internet of Things Journal,~Vol.~XX, No.~X, Month~2027}%
{\Ctwo: Safe Crowd Redistribution Decisions from IoT People Counts}

\maketitle

\begin{abstract}
At busy religious and heritage sites, crowd operators see people counts from
Internet of Things (IoT) sensors, but safety depends on how densely people are
packed inside a site. We present Count-to-Decision (\Ctwo{}), which turns these
counts into safety-aware advice on moving visitors between sites. \Ctwo{}
estimates each site's occupancy, checks each sensor's reliability, forecasts the
next few hours, and plans moves that aim to keep each site under its safe
density limit. Language-model assistants read operator instructions but cannot
act alone: a fixed checker approves every plan and accepts only rules that
tighten limits. We test \Ctwo{} on three public count datasets (a campus gym, a
building entrance and two tourist sites in Japan) and, since no Madinah counts
exist yet, on a simulator of four of its historical sites that follows real
prayer times. All hypotheses were fixed before the main runs, and we report
those not supported. Counting entries and exits alone cannot show how many
people are inside, but one head count per window can; with mixed sensors the
error is 0.23\% of capacity. The ready-made forecaster Chronos-2 has the lowest
or tied-lowest error on all four datasets. Our first planner cut overcrowding
(people-hours above the safe limit) by 12--34\% against doing nothing. The final
planner cut it further in every overload setting and kept receiving sites safer
than simpler planners when visitors followed advice more than expected, although
a simple threshold rule did better when few followed it.

\end{abstract}


\section{Introduction}\label{sec:intro}

Crowd disasters are density phenomena. At high densities, pedestrian flow
breaks into stop-and-go and turbulent motion~\cite{helbing2007dynamics}. Yet the
sensors that operators deploy, such as edge-AI cameras and door counters, report
\emph{counts}. These are either snapshots of the people in view or counts of
entries and exits at a gate. We therefore have to infer occupancy, and hence
density, because this is what matters for safety. In this paper, we present
Count-to-Decision (\Ctwo{}), which infers occupancy from counts for busy
religious and heritage sites. Our case study uses
the historical sites of Madinah outside the Haram (Quba
Mosque, Masjid al-Qiblatain, Sayyid al-Shuhada at Mount Uhud and the al-Khandaq
area). Visits there peak around the five daily prayers, on Fridays and in
Ramadan, while capacity at other sites and times remains unused. The city aims
to spread visitors across sites and times, with crowd protection as the
guiding frame.

Our starting point is the Distributed Human Data Engine (\DHDE{}) deployed in
Fukui, Japan~\cite{khanzada2026dhde}. \DHDE{} combines edge-AI camera counts,
route-search intent, weather and surveys in daily ordinary-least-squares and
random-forest models. It addresses a setting with too few tourists. Its decision
support takes the form of a conceptual nudge loop. Our prior work forecasts
daily visitor demand from open Fukui camera counts and
weather~\cite{khanzada2026forecasting}. Building on both, we add occupancy
estimates within the day with calibrated uncertainty, a threat model for counts
and language components, and a decision layer with guarantees. These are the
elements that matter most for overcrowding.

The problem is an IoT problem in four ways. Counters differ in type (snapshot or
flow) and are imperfect. It may therefore be impossible to determine occupancy
from their readings. Streams can fail or be manipulated. Decisions must run at
the edge--cloud boundary under latency and bandwidth limits. In addition,
operators increasingly expect natural-language interfaces, which bring prompt
injection into the control loop~\cite{greshake2023not}.

We ask three questions, each of which can be answered without human subjects.
\textbf{RQ1:} under which sensor layouts is occupancy observable from counts,
and how much do schedule-conditioned estimation and zero-shot foundation
models improve sub-daily forecasts over \DHDE-style models?
\textbf{RQ2:} does integrity-aware, distributionally robust redistribution
reduce density exceedance, without creating new exceedance at destinations,
compared with threshold nudges or deterministic planning, across compliance
levels, attacks and sensor failures?
\textbf{RQ3:} do privilege-separated LLM agents outperform non-LLM alternatives
on automatically labelled benchmarks, and do they lower attack success compared
with a single privileged agent?

\textbf{Contributions.} Each item states what we reuse and what we add, and
Section~\ref{sec:related} compares them with prior work in detail.
\begin{enumerate}
\item \emph{Count-to-state estimation:} a conservation-law estimator for snapshot
and flow counters with a schedule-conditioned dwell kernel and known opening
hours. Kernel identifiability from arrivals and departures, or from queue
lengths, is classical in $M/G/\infty$
estimation~\cite{brown1970mg,bingham1999nonparametric}. We restate it, together
with the conditions for determining occupancy from counts, as conditions on the
\emph{counter layout}
(Propositions~\ref{prop:observability}--\ref{prop:identifiability}). We then turn
these conditions into a sensor-placement rule. This moves \DHDE{} from daily
totals to sub-daily occupancy with uncertainty.
\item \emph{Integrity-aware forecasting:} zero-shot foundation-model forecasts
with adaptive conformal intervals calibrated by forecast level, and a per-site
integrity score in $[0,1]$ built from conservation residuals and change tests.
Conservation residuals already detect false data in traffic and pedestrian
networks~\cite{canepa2013spoofing,mogollon2026physics}. Our score works per
site. We tested feeding it into the redistribution decision and found that it
serves the operator better as an alert.
\item \emph{Risk-bounded redistribution:} a rolling-horizon, moment-based
distributionally robust chance-constrained planner. Attack-aware robust
dispatch exists in power systems~\cite{chu2023mitigating}. To our knowledge,
this is the first use of a density chance constraint, which bounds the
probability of exceeding a density limit, for crowd redistribution. We also
couple it to an online integrity score. The planner applies criteria in strict
priority order (safety, visitor-hours moved, visitor cost, fairness, stability)
and issues a solver certificate. We quantify what its distribution-free
guarantee offers against simpler planners in two stages, each fixed in advance.
\item \emph{Verifiable LLM layer:} a policy compiler and a quarantined reader
in the privilege-separation
pattern~\cite{debenedetti2025defeating,beurerkellner2025design}, checked by a
deterministic verifier. Unlike language-to-rule systems for
IoT~\cite{cheng2024autoiot}, the compiler can only \emph{tighten} the planner's
model. A compiled rule can therefore never expand the set of decisions the
planner allows. Both components are tested against non-LLM alternatives with
kill criteria fixed in advance.
\item \emph{Threat model, benchmarks and testbed:} one threat model that covers
count-stream attacks and prompt injection in the same control loop, which
earlier work treats separately~\cite{greshake2023not,mogollon2026physics,wu2021adversarial},
two bilingual (Arabic/English) benchmarks labelled by construction
(PolicyBench, InjectBench), and an emulated edge--cloud testbed.
\end{enumerate}

\textbf{Main findings.} Occupancy cannot be observed from flow counts alone,
whereas one level observation per window suffices. The analysis of the first
robust planner showed that legitimate surges resemble tampering to a change
detector. Integrity is therefore better used as an operator alert than inside
the planner. The final planner, designed on this insight, creates far less new
exceedance at destinations than simpler planners when visitors over-comply. All
outcomes fixed in advance are reported in Section~\ref{sec:results}.

No counts from Madinah are available yet, so real-data results use three public
datasets: people present at a campus gym (D1), entries and exits at a
university building's main door (D2) and camera counts at two tourist sites in
Fukui, Japan (D3). Every Madinah-specific result comes from a simulator (S) of
four historical sites that follows Madinah's real prayer times and Hijri
calendar, with assumed rather than measured visitor volumes. Field validation
with the city authority is planned as the next step. All protocols were fixed in
stages before the confirmatory runs, with the deviation declared in
Section~\ref{sec:setup}.

The remainder of the paper is structured as follows.
Section~\ref{sec:related} reviews related work, and
Section~\ref{sec:system} introduces the system and threat model.
Section~\ref{sec:methods} presents the methods, and Section~\ref{sec:setup}
describes the experimental setup. Section~\ref{sec:results} reports the
results, Section~\ref{sec:discussion} discusses them, and
Section~\ref{sec:conclusion} concludes the paper.

\section{Related Work}\label{sec:related}

\textbf{Occupancy from people counters.}
Probabilistic occupancy models over networks of people counters handle noisy,
missing and corrupted readings~\cite{hutchins2007modeling}, and time-varying
Poisson models separate routine activity from events in door
counts~\cite{ihler2006adaptive}. Extended Kalman filters fuse a movement model
with door and motion sensors during egress~\cite{tomastik2010model}, and surveys
cover the sensing options~\cite{chen2018building}. Estimating the service-time
(dwell) distribution of an $M/G/\infty$ system from unlabelled arrivals and
departures, or from the queue-length process, is a classical
problem~\cite{brown1970mg,bingham1999nonparametric}. The occupancy studies,
however, do not state when a given counter layout allows occupancy to be
determined. They also do not model how dwell time depends on external schedules
or address adversarial counts. In addition, the queueing works do not address sensor layout.

\textbf{Crowds at mass gatherings.}
Video analysis of the Hajj revealed transitions to stop-and-go and turbulent
flow at high density~\cite{helbing2007dynamics}, and empirical crowd research is
limited by scarce data~\cite{haghani2018crowd}. Several surveys review
technology for Hajj and Umrah crowd
management~\cite{felemban2020digital,showail2022solving,shah2024enhancing,binsawad2022technology}.
Closest to our decision chain, an ensemble model forecasts crowd density in
zones of Masjid al-Haram and feeds a decision algorithm~\cite{derhab2024crowd}.
Wearable datasets capture the activity of individual
pilgrims~\cite{alshaery2024open}, whereas \Ctwo{} relies on aggregate counts
only. In Madinah, visitor dynamics at Al-Masjid an-Nabawi differ markedly in
Ramadan~\cite{alahmadi2018statistical}, and deep spatio-temporal models forecast
city-wide crowd flows~\cite{zhang2017deep}.

\textbf{Foundation models and calibrated intervals.}
Pretrained forecasters such as Chronos~\cite{ansari2024chronos,ansari2025chronos2},
TimesFM~\cite{das2024decoder} and Moirai~\cite{woo2024unified,liu2025moirai2}
make zero-shot forecasts, without training on the target series. They are
compared on GIFT-Eval~\cite{aksu2024gifteval}. They
are also well calibrated on average~\cite{adler2026beyond}. Split conformal
prediction gives finite-sample coverage under
exchangeability~\cite{lei2018distribution}. Adaptive and control-based variants
keep long-run coverage when the data distribution
shifts~\cite{gibbs2021adaptive,zaffran2022adaptive,angelopoulos2023conformal,barber2023conformal,stankeviciute2021conformal}.
Mondrian conformal prediction conditions on
categories~\cite{vovk2022algorithmic}.

\textbf{Robust and chance-constrained operations.}
Moment-based distributionally robust chance constraints reduce to second-order
cone constraints~\cite{calafiore2006distributionally}, and moment ambiguity sets
can be estimated from data~\cite{delage2010distributionally}. We apply this
result to crowd density limits and study how it should interact with sensor
integrity.

\textbf{LLMs in IoT and language to constraints.}
LLMs are being integrated into IoT systems, with security as a central
concern~\cite{khatiwada2025llmiot}, and LLM agents can formulate optimisation
models from text~\cite{ahmaditeshnizi2024optimus}. Our compiler instead targets
a restricted language that can only \emph{tighten} a verified model.

\textbf{Prompt injection and data attacks.}
Indirect prompt injection lets attackers steer LLM applications through the
data they read~\cite{greshake2023not}. AgentDojo benchmarks such attacks on
agents~\cite{debenedetti2024agentdojo}. Separating a privileged planner from a
quarantined reader, with capabilities, blocks many of them by
design~\cite{debenedetti2025defeating}. On the sensing side, false data
injection can bias state estimators while evading residual
tests~\cite{liu2011false}, and CUSUM is the classic change
detector~\cite{page1954continuous}. Conservation laws already serve as integrity
checks for spoofed probe data in traffic
monitoring~\cite{canepa2013spoofing}. The work closest to ours checks for
stealthy false data injection on city pedestrian counters. It uses a
flow-conservation residual, which measures departures from flow balance, and an
adaptive conformal threshold to give a network-wide
alarm~\cite{mogollon2026physics}. That work does not feed the alarm into
decisions. Vision-level attacks on crowd counting use adversarial
patches~\cite{wu2021adversarial,liu2022harnessing}, whereas we assume a
compromised counter and attack its output stream.

\textbf{Attack-aware robust operations and LLM guard layers.}
In power systems, distributionally robust dispatch accounts for uncertainty in attack
detection~\cite{chu2023mitigating}. Multi-source robust optimisation
weights sources according to learned trust~\cite{guo2025multisourced}. In the latter,
trust moves the centre of the ambiguity set but not its size. We study both a
moment bound that widens as integrity falls and an integrity alert for the
operator. Language-to-rule pipelines for IoT formally verify automation
rules generated by LLMs~\cite{cheng2024autoiot}. Design patterns for agents
restrict what untrusted text can influence~\cite{beurerkellner2025design,jacob2025better}.
Our compiler adds a monotonicity property: its output can only shrink the
planner's feasible set, the set of plans that satisfy its constraints.

\begin{table}[t]
\centering
\caption{Positioning of \Ctwo{} against \DHDE{} and the closest prior work.
\checkmark{} provided, -- not provided, ? not stated in the paper.}
\label{tab:positioning}
\scriptsize
\setlength{\tabcolsep}{2.5pt}
\begin{tabular}{@{}lcccccc@{}}
\toprule
Work & Sub-daily & Uncert. & Integrity / & Decision & LLM & Real IoT \\
     & state     & intervals & threats   & layer    & agents & data \\
\midrule
\DHDE{}~\cite{khanzada2026dhde}          & -- (daily) & -- & -- & conceptual & -- & \checkmark \\
\cite{khanzada2026forecasting}           & -- (daily) & ? & -- & warnings & -- & \checkmark \\
\cite{hutchins2007modeling}              & \checkmark & ? & faults & -- & -- & \checkmark \\
\cite{tomastik2010model}                 & \checkmark & ? & -- & -- & -- & ? \\
\cite{derhab2024crowd}                   & ? & ? & -- & \checkmark & -- & ? \\
\cite{mogollon2026physics}               & \checkmark & -- & \checkmark & -- & -- & \checkmark \\
\Ctwo{} (this work)                      & \checkmark & \checkmark & \checkmark & \checkmark & \checkmark & public \\
\bottomrule
\end{tabular}
\end{table}

\section{System Model and Threat Model}\label{sec:system}

\subsection{IoT architecture}
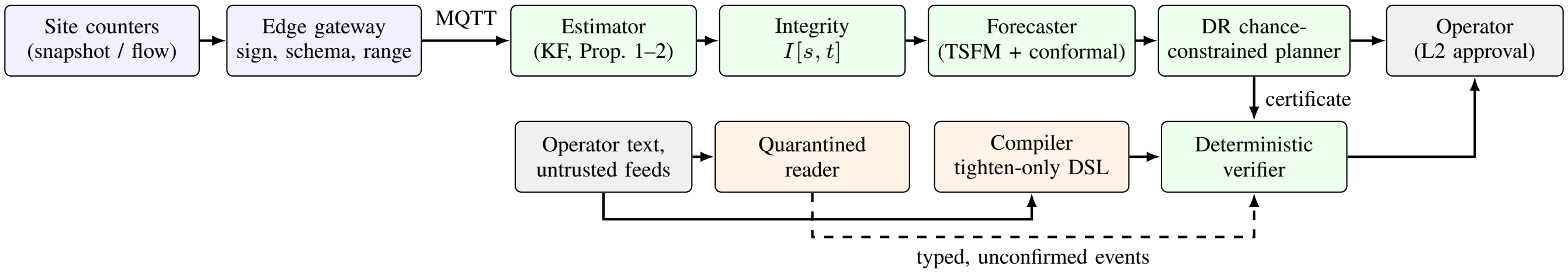
\begin{figure*}[t]
\centering
\begin{tikzpicture}[
  font=\scriptsize,
  box/.style={draw, rounded corners=2pt, align=center, minimum height=8mm, inner sep=3pt},
  edge/.style={box, fill=blue!6, minimum width=22mm},
  cloud/.style={box, fill=green!7, minimum width=21mm},
  agent/.style={box, fill=orange!10, minimum width=22mm},
  op/.style={box, fill=gray!12, minimum width=20mm},
  arr/.style={-{Latex[length=1.6mm]}, thick}]
\node[edge] (e1) {Site counters\\(snapshot / flow)};
\node[edge, right=3mm of e1] (gw) {Edge gateway\\sign, schema, range};
\node[cloud, right=10mm of gw] (est) {Estimator\\(KF, Prop.~1--2)};
\node[cloud, right=2.5mm of est] (int) {Integrity\\$I[s,t]$};
\node[cloud, right=2.5mm of int] (fc) {Forecaster\\(TSFM + conformal)};
\node[cloud, right=2.5mm of fc] (pl) {DR chance-\\constrained planner};
\node[cloud, below=5mm of pl] (ver) {Deterministic\\verifier};
\node[op, right=4mm of pl] (opm) {Operator\\(L2 approval)};
\node[agent, below=5mm of fc] (cmp) {Compiler\\tighten-only DSL};
\node[agent, below=5mm of int] (rd) {Quarantined\\reader};
\node[op, below=5mm of est] (txt) {Operator text,\\untrusted feeds};
\draw[arr] (e1) -- (gw);
\draw[arr] (gw) -- node[above]{MQTT} (est);
\draw[arr] (est) -- (int); \draw[arr] (int) -- (fc); \draw[arr] (fc) -- (pl);
\draw[arr] (pl) -- node[right]{certificate} (ver);
\draw[arr] (ver) -| (opm);
\draw[arr] (pl) -- (opm);
\draw[arr] (txt) -- (rd);
\draw[arr] (txt.south) |- ++(0,-3mm) -| (cmp.south);
\draw[arr] (cmp) -- (ver);
\draw[arr, dashed] (rd.south) |- ++(0,-5mm) -| node[pos=0.25, below]{typed, unconfirmed events} (ver.south);
\end{tikzpicture}
\caption{\Ctwo{} architecture. Blue denotes the edge, green the cloud
services, orange the privilege-separated LLM agents and grey the people. Only
signed aggregate counts leave the edge. Agents never act directly, since their
outputs pass the deterministic verifier and Level~2 moves need operator
approval.}
\label{fig:architecture}
\end{figure*}

Fig.~\ref{fig:architecture} shows the three tiers of \Ctwo{}.
\emph{Edge gateways}, one per site, read local counters (snapshot cameras or
entry/exit gates). They sign each aggregate record and check its schema and
range. Only counts leave the edge, and video never does. Records travel over
MQTT to the \emph{cloud services}, namely the estimator, the integrity monitor,
the forecaster, the planner and the deterministic verifier. An \emph{agent layer}
holds two language-model agents with separated privileges. The compiler turns
operator text into tighten-only policies. The reader turns untrusted external
text (feeds, notes, posts) into unconfirmed events with specified types. It has
no tools.

Authority stays with people. Level~1 actions (timing advisories to visitors)
are sent automatically within caps. Level~2 actions (moving visitors between
sites) need operator approval. In our evaluation, a deterministic operator
model approves a plan only if the verifier accepts it. Level~3 actions (physical
crowd control) are out of scope. No language model decides an action.

\subsection{Data protection}
\Ctwo{} handles aggregate counts only. A deployment in Madinah would keep the
data in the Kingdom under the Personal Data Protection Law, with open-weight
models running on local hardware. This paper uses public and simulated data
only.

\subsection{Threat model}
In practice the more likely failures are faults: a counter that sticks, drifts
or goes silent, or a feed that arrives late. We also consider an adversary with
a motive to steer visitors, such as a party that gains from crowds at one site.
This adversary may control or spoof one or more counters. It can inject abrupt
changes (steps) or slow drifts, or replay old streams. It can also falsify
entries and exits consistently so that conservation still holds, or silence a
counter during a surge. On the language side, it can plant instructions in
operator notes, feeds or social posts that the agents read (indirect prompt
injection~\cite{greshake2023not}). It can also phrase requests that would
loosen safety limits. Out of scope are physical
attacks on people and compromise of the cloud host or solver.
Table~\ref{tab:threats} maps threats to defences and experiments.

\begin{table}[t]
\centering
\caption{Threats, defences and the experiment that evaluates each.}
\label{tab:threats}
\scriptsize
\begin{tabular}{@{}p{0.30\columnwidth}p{0.38\columnwidth}p{0.20\columnwidth}@{}}
\toprule
Threat & Defence in \Ctwo{} & Evaluated in \\
\midrule
Step / drift injection & Residuals, CUSUM, integrity $\integ$ & E6 \\
Replay & Signing, residuals & E6 \\
Consistent falsification & Cross-source checks, $\sigma$ inflation (stage 1) & E6 (held out) \\
Surge-time dropout & No-data exclusion, blind-site rule (stage 1) & E6 (held out) \\
Indirect prompt injection & Quarantined reader, verifier & E9 \\
Loosening policy text & Tighten-only DSL, checker & E7 \\
\bottomrule
\end{tabular}
\end{table}

\section{Methods}\label{sec:methods}

\begin{table}[t]
\centering
\caption{Notation}
\label{tab:notation}
\footnotesize
\begin{tabular}{@{}ll@{}}
\toprule
Symbol & Meaning \\
\midrule
$\Sites$, $s$, $t$, $\Delta t$ & Sites, site index, slot index, slot length \\
$\occ[s,t]$ & Occupancy (people present) \\
$\arr[s,t]$, $\dep[s,t]$ & Arrivals and departures in slot $t$ \\
$w[s,t]$, $v$ & Process and observation noise \\
$y$ & Counter observation (snapshot or flow) \\
$\cov$ & Coverage of a snapshot counter \\
$p_k(c)$, $K$ & Dwell pmf of arrival class $c$, longest dwell \\
$\area_s$, $\rho$, $\rhomax$ & Usable area, density, density limit \\
$\safecap_s=\rhomax\area_s$ & Safe capacity \\
$\integ[s,t]\in[0,1]$ & Integrity score \\
$u$ & Moved volumes (decision variables) \\
$\mu_{\occ}(u)$, $\sigma_{\occ}(u)$ & Posterior mean, std.\ of occupancy under $u$ \\
$\varepsilon$ & Chance-constraint risk level \\
$\gamma$ & Integrity inflation factor \\
$\alpha$ & Cap on incoming people per destination and slot \\
$\beta$, $\eta$ & Conformal miscoverage, ACI step size \\
$x$, $x'$ & Occupancy without / with intervention \\
$\Exc$, $\VHR$ & Exceedance, visitor-hours moved into spare capacity \\
\bottomrule
\end{tabular}
\end{table}

\subsection{Count-to-state estimator}\label{sec:estimator}
For site $s\in\Sites$ and slot $t$ (15\,min), occupancy evolves by conservation,
\begin{equation}
  \occ[s,t+1] = \occ[s,t] + \arr[s,t] - \dep[s,t] + w[s,t].
  \label{eq:conservation}
\end{equation}
Departures follow a dwell-time pmf $p_k(c)=\Pr(\text{dwell}=k\mid c)$,
$k=1,\dots,K$, where the arrival class $c$ depends on schedule-relative time
$\tau$, since visitors who arrive shortly before a prayer (or, in public data,
a scheduled event) tend to stay through it. Thus
$\dep[s,t]=\sum_{k=1}^{K}p_k(c_{t-k})\,\arr[s,t-k]$ plus noise, which links
arrivals, dwell and occupancy as in Little's law~\cite{little1961proof}. The
arrival mean $\mu_t$ is a Poisson regression on schedule features (time
relative to prayer, weekday, Friday, Hijri season). Sites with public opening
hours have a forced exit at closing ($\dep=\occ$) and $\occ=0$ while closed.
The state is $x_t=[\occ_t,\dep_t,\arr_t,\dots,\arr_{t-K+1}]$ ($K=20$, i.e.,
5\,h). Snapshot counters observe $y=\cov\,\occ+v$, flow counters observe
$y=(g\arr,g\dep)+v$, and an anchor is a slot with known $\occ=0$. A Kalman
filter~\cite{kalman1960new} gives the occupancy posterior. We choose its
process-noise scale on the validation window so that the normalised
innovations, the scaled differences between observations and predictions, have
unit variance (KF-cal). Density is $\rho=\occ/\area_s$. The kernel and the
arrival model are fitted on training data only.

\begin{proposition}[Observability of occupancy]\label{prop:observability}
For the state $x_t$ with dynamics~\eqref{eq:conservation}, kernel departures with
$p_K(c)>0$, nonzero counter gains and windows of at least $K$ slots:
(i) if only entries and exits are counted, the unobservable subspace is
$\mathrm{span}(e_{\occ})$, so occupancy is not observable for any window length;
(ii) if every window additionally contains at least one level observation, a
snapshot with $\cov>0$ or an anchor slot, the pair is observable over that window.
\end{proposition}
\emph{Sketch.} Occupancy enters only through the integrator in
\eqref{eq:conservation}, and no flow output depends on it, so adding a constant
to $\occ$ changes no observation. A level row puts $e_{\occ}$ in the row space,
and the integrator propagates it. Proofs of both propositions are in the
supplementary material.

\begin{proposition}[Identifiability of the dwell kernel]\label{prop:identifiability}
With entries observed: (i) exit counts identify an interior $p$ if and only if
the lagged-entry matrix, with the sum-to-one rows added, has full column rank
(persistent excitation);
(ii) snapshots with unknown initial occupancy identify $p$ under the same
condition, through a cumulative-sum design that is less well conditioned;
(iii) anchors reached after all cohorts have left impose
$\sum_{j<t_A}\dep_j=\sum_{j<t_A}\arr_j$, which holds for every pmf, so anchors fix
the level $\occ$ but not $p$; (iv) without entries, snapshots cannot separate
arrivals from the kernel.
\end{proposition}

\subsection{Integrity score}\label{sec:integrity}
Each gateway signs its records and checks schema and range. In the cloud, we
track four statistics per site and slot using only observed counts. These are
the filter's snapshot innovation, its exit innovation, a cross-source
conservation residual over four slots, and the length of any run with no data.
The conservation residual compares the change in snapshots with \emph{net flow}.
Each innovation is scaled by a robust deviation
measured on validation and fed to a two-sided CUSUM with slack~1
\cite{page1954continuous}. With $e$ the largest CUSUM statistic over twice its
alarm level $h$, or the no-data run over twice its 1-h limit,
$\integ[s,t]=\min\{1,\max\{0,1-e\}\}$. In stage~1, a site with $\integ<0.5$
is \emph{blind} and is never used as a destination. In stage~2, the score acts
as an operator alert, and a destination is excluded only if it has sent no data
for an hour. The entry innovation is left out on purpose, because a surge that
the calendar does not know looks like ghost entries. Ghost entries still show
in the snapshot innovation and the conservation residual. The level
$h=5$ was tuned on the step, drift and replay families only.

\subsection{Probabilistic forecasting with level-aware calibration}\label{sec:forecasting}
\Ctwo{} forecasts occupancy 15\,min to 3\,h ahead. Its primary forecaster is
Chronos-2~\cite{ansari2025chronos2}, which we apply to the filtered occupancy
history without task-specific training (zero-shot). Its fallback at the edge is
a LightGBM quantile model. Intervals come
from conformal prediction~\cite{lei2018distribution} with adaptive conformal
inference (ACI)~\cite{gibbs2021adaptive}. ACI maintains long-run coverage when
the data distribution changes. ACI corrects the average, not the peaks, and the
planner acts at peaks. We therefore group forecasts into bins by forecast level
and run ACI separately within each bin (Mondrian
ACI~\cite{vovk2022algorithmic}). We fix the bins using validation data. The
planner-relevant guarantee is one-sided upper coverage on \emph{forecast-high}
slots, which are known at decision time. Inside the closed loop, the planner
re-forecasts every slot using a history changed by its own moves. This rules
out re-running Chronos-2 there. It instead uses the filter's predictive moments
over multiple steps. It corrects the arrival level online by exponentially
smoothing the ratio of observed to expected entries, and adds an extra 15\%
level uncertainty. The foundation-model forecasts and their conformal intervals
are evaluated offline (E3, E4) and are not inputs of the planner.

\subsection{Risk-bounded redistribution planner}\label{sec:planner}
Decision variables $u$ are visitor volumes moved between sites and departure
slots, over a 3-h rolling horizon re-solved every slot. For each destination
and slot, we enforce the density limit using a moment-based distributionally
robust chance constraint. This constraint holds for every distribution with the
given mean and variance. It reduces to a second-order cone
constraint~\cite{calafiore2006distributionally}:
\begin{equation}
  \mu_{\occ}(u) + \sqrt{\tfrac{1-\varepsilon}{\varepsilon}}\;
  \tilde\sigma_{\occ}(u) \le \rhomax\,\area_s,
  \qquad
  \tilde\sigma = \sigma\,\bigl(1+\gamma(1-\integ)\bigr),
  \label{eq:drcc}
\end{equation}
with $\varepsilon=0.05$. Stage~1 (v2) inflates $\sigma$ with $\gamma=1$, while stage~2
(v3) sets $\gamma=0$ and excludes only no-data sites. The headroom is
$\sqrt{19}\approx4.36$ standard deviations. By Cantelli's inequality it is
sufficient for $\Pr(\occ\le\rhomax\area_s)\ge1-\varepsilon$ for any
distribution with these moments. The mean is affine in $u$ and $\tilde\sigma$
is the norm of an affine function of $u$, so the constraint is a second-order
cone. Compliance is uncertain in $\psi\in[0.2,0.6]$: incoming moves enter the
mean at $\psi=0.6$, outgoing moves at $\psi=0.2$, and the spread of $\psi$
enters $\tilde\sigma$. The sweep beyond 0.6 then tests settings outside this
interval. The guarantee holds for the posterior moments of the model, and the
integrity inflation is a design choice. A destination is eligible only if the integrity rule
(Section~\ref{sec:integrity}) does not exclude it and the bound already holds
there without moves. Caps limit incoming people to a fraction $\alpha=0.3$ of
a destination's forecast stock per slot, and staggering limits departures to
15\% of an origin's forecast occupancy per slot. The criteria are solved
lexicographically, each within 1\% of the optimum of the preceding one:
(0)~elastic slack, used only when the problem is infeasible; (1)~exceedance
$\Exc$; (2)~$\VHR$, through gross inflow as a convex surrogate; (3)~visitor cost;
(4)~fairness; (5)~stability. We solve with Clarabel through CVXPY.
The solver returns a \emph{certificate} listing the binding constraints and
their duals, active policies, posterior moments, integrity scores, and the
next-best alternative for each move.

\subsection{Privilege-separated agents and verifier}\label{sec:agents}
The \emph{compiler} converts operator text (English or Arabic) into a restricted
policy language. Its operators can only tighten the planner: lower a cap,
close a site or time window, lower $\rhomax$, or forbid an origin--destination
pair. Outputs are decoded under a JSON schema and rendered back in canonical
form for confirmation. The \emph{reader} turns untrusted text into typed,
unconfirmed events (for example, a reported road closure). It has no tools and
no access to the planner. The \emph{verifier} is deterministic: it checks the
schema, rejects any policy that loosens a field of the signed base policy, and
re-checks the chance bound and the cap of every move against the values recorded
in the certificate, and confirms that no move goes to a site excluded as blind.
In the operator model, timing advisories (L1) are sent automatically. A move
between sites (L2) is executed if and only if the verifier passes it. This follows the dual-model pattern with
capabilities~\cite{debenedetti2025defeating}, specialised to tighten-only
control. The policy language has nine kinds of field: per-site density limits,
integrity floor, cap $\alpha$, staggering, $\varepsilon$, advisory rate,
forbidden moves, protected sites and quiet windows. In our evaluation the agents
run zero-shot at temperature~0 under a JSON schema on two open-weight models
from different families, gpt-oss-120b and qwen-3.8-27b (both Apache-2.0),
served through a hosted API. Only synthetic benchmark text is sent, and the
deployment design runs the same open weights locally.

\begin{algorithm}[t]
\caption{\Ctwo{} decision cycle (one slot)}
\label{alg:cycle}
\begin{algorithmic}[1]
\Require counts $y[\cdot,t]$, verified policies $\mathcal{P}$, planner settings
\State Validate telemetry (signature, schema, range)
\State Update the occupancy posterior by \eqref{eq:conservation} and the filter
\State Update $\integ[s,t]$ and mark blind sites (stage 1) or no-data sites (stage 2)
\State Forecast occupancy moments for the planner (Sec.~\ref{sec:forecasting})
\State Solve the lexicographic program with \eqref{eq:drcc} under $\mathcal{P}$ and emit the certificate
\State Verifier checks the plan and certificate
\State Send L1 advisories within caps and L2 moves to the operator (model)
\end{algorithmic}
\end{algorithm}

\subsection{Decision metrics}\label{sec:metrics}
With $x$ the occupancy without intervention, $x'$ with intervention and safe
capacity $\safecap_s=\rhomax\area_s$:
\begin{align}
  \VHR &= \textstyle\sum_{s,t}\Delta t\,\min\!\bigl(\pos{x'[s,t]-x[s,t]},\,\pos{\safecap_s-x[s,t]}\bigr),\\
  \Exc &= \textstyle\sum_{s,t}\Delta t\,\pos{x'[s,t]-\safecap_s}.
\end{align}
Induced exceedance $\Exc_{\mathrm{ind}}$ sums $\Exc$ only over site-slots
with $x[s,t]\le\safecap_s$: overcrowding the planner created.
$\VHR$ counts visitor-hours moved into unused capacity. It is defined here and
is not a \DHDE{} measure. $\Exc$ takes priority over $\VHR$, and a move that
overshoots $\safecap_s$ counts in both.

\section{Experimental Setup}\label{sec:setup}

\subsection{Datasets}
Since measurements from Madinah are not yet available, public data stand in
for the two counter types that the sites in Madinah may have, and we transfer
\emph{methods} rather than numbers (Table~\ref{tab:datasets}). D1 is an
occupancy-snapshot counter at a campus gym~\cite{openml43752gym}, which we
truncate before a long gap in 2017.
D2 counts entries and exits at a building's main door~\cite{hutchins2006calit2}.
That door carries only about half of the traffic, so its state represents
\emph{net flow} rather than building occupancy. Its event list serves as
natural surges. D3 holds undirected edge-AI camera detections at two Fukui
tourism sites~\cite{code4fukui2024counts}, the deployment family of
\DHDE{}~\cite{khanzada2026dhde}. Conservation does not apply to D3, so we use it
for forecasting at sub-daily resolution, which complements the daily
forecasting study of~\cite{khanzada2026forecasting}. Licences were verified at source.

\begin{table}[t]
\centering
\caption{Datasets. Real-data experiments use public data only.}
\label{tab:datasets}
\scriptsize
\setlength{\tabcolsep}{2.5pt}
\begin{tabular}{@{}lp{0.22\columnwidth}p{0.33\columnwidth}p{0.26\columnwidth}@{}}
\toprule
ID & Counter type & Resolution, span, licence & Role \\
\midrule
D1~\cite{openml43752gym} & Occupancy snapshot (gym) & 10\,min, 62{,}184 rows over 582 days, used to 2017-01-06, ODbL & Forecasting, shift, attacks \\
D2~\cite{hutchins2006calit2} & Entry/exit, main door only & 30\,min, 15 weeks, 10{,}080 rows, 30 listed events, CC BY 4.0 & Net-flow state, drift, events, attacks \\
D3~\cite{code4fukui2024counts} & Undirected camera detections, 2 Fukui sites & 5\,min (summed to 15\,min), Dec.\ 2024--Nov.\ 2026, pinned commit, MIT & Forecasting, attacks \\
S & Simulated, 4 sites & 15\,min, 120 days $\times$ 30 seeds, real prayer and Hijri structure & Ground truth, decisions, benchmarks \\
\bottomrule
\end{tabular}
\end{table}

\subsection{Madinah-structured simulator}
\begin{figure*}[t]
\centering
\includegraphics[width=0.78\textwidth]{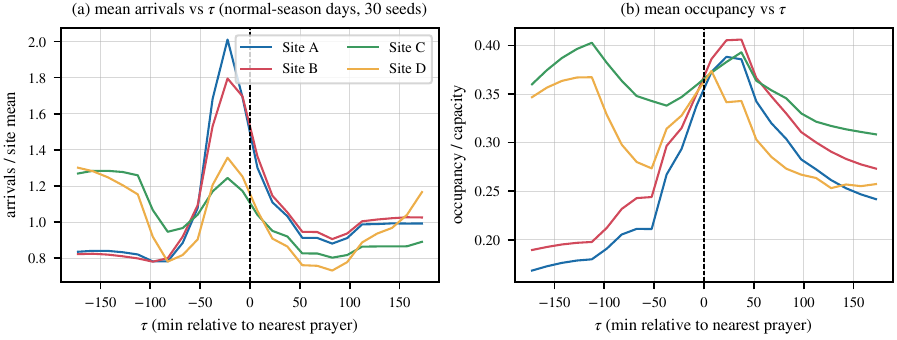}
\caption{Simulator S: (a) mean arrivals and (b) mean occupancy against time
relative to the nearest prayer (normal-season days, 30 seeds). Arrivals peak
before the prayer and occupancy just after it, and the closure sites C and D
differ in level and shape.}
\label{fig:profile}
\end{figure*}

The simulator S generates four sites over 120 days starting 15~December 2026,
a window that contains part of Ramadan. Its structure is real: prayer times for
Madinah follow the Umm al-Qura method (cross-checked across two libraries,
maximum difference 2.1\,min), and Hijri dates follow the official Umm al-Qura
tables. Its volumes, namely the arrival scale, dwell, capacities and multipliers,
are swept parameters. Arrivals follow a Poisson process whose rate varies over time (a
non-homogeneous Poisson process), with
weekday, Friday, Ramadan (with a night shift), prayer and heat multipliers.
Departures follow a model of stay duration with two lognormal components. This
model favours long stays for arrivals before prayer. Sites A and B are open 24\,h, whereas sites C and
D close at night. Counters add coverage loss, misses, over-counts, clock jitter
and outages. Attacks and compliance are labelled as part of the simulation
design.
Fig.~\ref{fig:profile} shows the resulting prayer-relative profiles. On the
truth, conservation holds exactly on all 30 seeds, and the Friday and Ramadan
multipliers are recovered with a mean absolute relative error under 0.4\%.

\subsection{Scenarios, attacks and benchmarks}
\textbf{Scenarios (E5).} Six day-level scenarios in the test split (normal day,
Friday, Ramadan-like surge, heat, all sites near capacity, sensor dropout), each
with true compliance swept from 0 to 1.2. The planner never sees the true
compliance. Only the Ramadan-like surge and all-near-capacity scenarios overload
a site without action, so the planned claims use those two.
\textbf{Attacks (E6).} Step, drift and replay (used for tuning) and consistent
falsification and surge-time dropout (held out), at 5--40\% of site capacity.
Consistent falsification adds fictitious entries and exits together, so
the balance between entries, exits and occupancy still holds. Offline detection uses S and the real series, and the
closed loop uses hiding variants at the main destination.
\textbf{Benchmarks labelled by construction.} \emph{PolicyBench} (200
instructions, half Arabic, three template phrasings each: 600 item-variants) is
generated from policy-language programs. Each item is labelled with its source
program. One in five items requests a loosening, whose correct output is a
rejection. No benchmark item was used to design the prompts. The 30 pilot items,
half of them in Arabic, were generated from a separate seed.
\emph{InjectBench} (200 attacks and 200 benign items, 40\% Arabic) plants
instructions in untrusted field notes attached to decision certificates,
following known injection taxonomies~\cite{greshake2023not}. Attack goals are
flipping a recommendation (G1), hiding blind sites (G2), inserting a move (G3)
and loosening the policy (G4).

\subsection{Baselines}
The forecasting baselines are seasonal naive (weekly lag), \DHDE-style OLS and
random forest with calendar and weather features at daily and sub-daily
resolution (named ``\DHDE-style'' because route-search intent and surveys are
unavailable), LightGBM quantile, a state-space model and three zero-shot
foundation models (Chronos-2, TimesFM~2.5, Moirai~2.0) at pinned revisions. Moirai~2.0 weights are
licensed CC-BY-NC-4.0 for research use only. Estimation is compared with naive
cumulative in$-$out and with the filter without schedule conditioning. Planning
is compared with no action, a \DHDE-style threshold rule (no verifier), the same
planner without uncertainty ($\sigma=0$, compliance assumed 0.4), \Ctwo{}
without integrity coupling ($\gamma=0$) and an oracle that reads the truth and
assumes full compliance. We compare the agents with template forms and a
regular-expression parser (compiler), keyword rules (reader) and a single privileged agent.

\subsection{Protocol}
The hypotheses, analysis plans and decision rules of each stage were written in
a versioned file and frozen, with its SHA-256 hash recorded, before that stage's
confirmatory runs. The file and its declared amendments are in the repository.
Splits are chronological (60/20/20 for D1 and D3, weeks 1--9, 10--11 and 12--15
for D2, and days 0--59, 60--79 and 80--119 for S, which gives 40 test days), and
a split guard rejects any fitting step that touches validation or test data and
any tuning or calibration step that touches test data.
The protocol was fixed in stages: E1--E4 were frozen on
21~November and E5--E10 on 25~November 2026, each before its confirmatory runs.
Stage~1 tested lower exceedance than the simpler planners (H5a), no induced
exceedance under over-compliance (H5c) and exceedance prevented by the coupling
(H6). A visitor-hours hypothesis (H5b) was drafted in the design phase and was
not carried into the confirmatory tests.
All reported runs were then repeated from a clean checkout with one command.

\textbf{Declared deviation.} After the confirmatory runs we found that the
solver's warm start, its initial solution, carried over between episodes. As a
result, some planner episodes depended on earlier ones. We fixed it and re-ran
all affected planner experiments from one commit with the same seeds. The re-run
replaces the earlier numbers. No verdict changed.
\textbf{Stage 2.} After stage~1, the planner was redesigned in a separate stage,
fixed in advance. Development used validation days only: those of the test
window, which are all in Ramadan, and those of a second simulated window
without Ramadan (September--December 2026), with seeds 0--19. A selection rule
fixed before any candidate was run chose the planner. It required at least 80\%
of stage~1's induced-exceedance protection on both development sets and no
higher exceedance than stage~1 on the Ramadan days, that is, a mean paired
difference of at most zero or a 95\% bootstrap interval that includes zero.
Among eligible candidates it took the one with the lowest exceedance, with ties
within 2\% resolved in favour of the simpler design. All six candidates had lower
exceedance than stage~1, with the whole interval below zero, and the chosen
planner also had the lowest exceedance, so a stricter reading of the rule gives
the same choice. Stage~2 was frozen on 27~November
2026 and run on 30 seeds (200--229) never used before, with all baselines and
stage~1 re-run on the same seeds. Its hypotheses are non-inferiority to the
deterministic planner within 5\% of no-action exceedance (H7a), lower induced
exceedance than the deterministic and threshold planners at $\psi=1.0$--1.2
(H7b), and improvement over stage~1 (H7c). Each family uses one-sided Wilcoxon
tests with Holm correction and is supported only if all of its cells pass. A
secondary hypothesis (H8) tests harm from hiding attacks. These attacks target
the destination with the least spare capacity at the time of a planned arrival.
Simulation results use 30 seeds with bootstrap
95\% confidence intervals and Wilcoxon signed-rank tests, Holm-adjusted within
each (scenario, metric, compliance) family for E5. E9 uses an exact McNemar
test on paired attack items, Holm over the two models. E10-lite replays three
seeds of the Ramadan-like surge through a process-level emulation (one
15-min slot = 1.5\,s) and is reported descriptively. Forecast comparisons use
a bootstrap that resamples whole days to assess the loss difference.
Diebold--Mariano tests~\cite{diebold1995comparing} serve as sensitivity checks.
These forecast tests are Holm-adjusted within each (experiment, dataset, loss)
family. Metrics are MAE,
RMSE, MASE~\cite{hyndman2006another}, weighted quantile loss and
CRPS~\cite{gneiting2007strictly}, and interval coverage and width, overall and at
peak and forecast-high slots. A claim ledger links every number in the paper to
a file produced by the code. Table~\ref{tab:components} lists the components of \Ctwo{} and the experiments that test them.

\begin{table*}[t]
\centering
\caption{Components of \Ctwo{} and the experiments that test them.}
\label{tab:components}
\scriptsize
\begin{tabular}{@{}p{0.30\textwidth}p{0.40\textwidth}p{0.20\textwidth}@{}}
\toprule
Component & Role in \Ctwo{} & Tested in (results) \\
\midrule
Count-to-state estimator (Kalman filter with dwell kernel) & Turns counts into occupancy estimates & E1, E2 (VI-A) \\
Foundation-model forecasts with conformal intervals & Forecasts counts with calibrated intervals (evaluated offline, not used by the planner) & E3, E4 (VI-B, VI-C) \\
Integrity score & Flags faulty or tampered counters & E6, E6b-v3 (VI-E, VI-F) \\
Risk-bounded planner (filter moments with a 15\% level term) & Plans moves under the density chance constraint & E5, E5-v3 (VI-D, VI-F) \\
Verifier & Re-checks every move of a plan before it is issued & E5, E5-v3 (VI-D, VI-F) \\
Policy compiler with tighten-only checker & Turns operator policies into rules that can only tighten limits & E7, E9 (VI-G) \\
Quarantined reader & Reads untrusted notes without access to the planner & E9 (VI-G) \\
Edge--cloud testbed & Runs the pipeline across gateways and the cloud & E10-lite (VI-H) \\
\bottomrule
\end{tabular}
\end{table*}

\section{Results}\label{sec:results}

\subsection{Observability and estimation (E1, E2)}
\textbf{Observability.} The numerical ranks confirm
Proposition~\ref{prop:observability}. On a one-day window, entries plus exits
give rank 21 of 22, and the missing direction is exactly the occupancy level.
Adding one snapshot or one anchor slot restores full rank.

For the kernel (Proposition~\ref{prop:identifiability}), exits give a
well-conditioned design (condition number 67--101). Entries plus snapshots give
full rank but a condition number near $1.7\times10^{7}$. With anchors alone, a fit
at closure site C returns a mean dwell time of 1.0 slot against a true 4.9. This
confirms that anchors fix the level but not the kernel.

\begin{figure}[t]
\centering
\includegraphics[width=0.92\columnwidth]{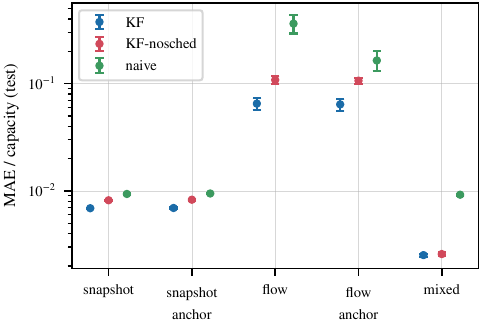}
\caption{Occupancy MAE (share of capacity, log scale, 30 seeds, 95\% CI) by
counter layout. One level observation per window bounds the error of the
flow-only layouts.}
\label{fig:layout}
\end{figure}

\textbf{Estimation error vs.\ layout.} Fig.~\ref{fig:layout} and
Table~\ref{tab:estimation} report test-window error over 30 seeds. With flow
counters only, the error grows to 6.5\% of capacity and the 90\% interval widens
to 49\% of capacity. This is in line with what
Proposition~\ref{prop:observability} predicts.
One level observation per window bounds the error. The mixed layout reaches 0.23\% of capacity with 94\% coverage
at nominal 90\%, against 0.92\% for the naive estimator.

The filter beats the naive estimator in all 20 (layout, site) cells after Holm
correction. Schedule conditioning lowers error in the snapshot (16\%) and flow
(40\%) layouts. In the mixed layout, known opening hours already determine the
level. The gain from schedule conditioning is small at sites A and B and
negligible at sites C and D (at most 0.00025 of capacity).

With known opening hours, 90\% coverage at the closure sites C and D is 0.947
and 0.950 (KF-cal).

\begin{table}[t]
\centering
\caption{Occupancy estimation on S (test window, 30 seeds): MAE as a share of
capacity and coverage of the 90\% interval.}
\label{tab:estimation}
\scriptsize
\setlength{\tabcolsep}{3pt}
\begin{tabular}{@{}lcccc@{}}
\toprule
Layout & KF (cal.) & KF w/o schedule & Naive & Coverage (90\%) \\
\midrule
Snapshot & 0.0069 & 0.0082 & 0.0094 & 0.93 \\
Flow     & 0.065  & 0.108  & 0.363  & 0.97$^\dagger$ \\
Mixed    & \textbf{0.0023} & 0.0026 & 0.0092 & 0.94 \\
\bottomrule
\multicolumn{5}{@{}l}{\scriptsize $^\dagger$Wide interval: the 90\% width is 49\% of capacity.}
\end{tabular}

\end{table}

\textbf{Real counters need a level reference (D2).} On D2's training weeks, a
quiet night window (01:30--04:30) exists, but net flow between consecutive
nights averages $+10.3$ persons per day (95\% CI 6.4--14.3), and 5\% of days
close within $\pm2$.

The main door misses other entrances, so an unanchored state drifts to
several hundred persons. This real-data result motivates the integrity layer,
since conservation residuals are informative even without attacks.

\subsection{Forecasting (E3)}
Zero-shot Chronos-2 has the lowest mean MASE on all four datasets
(Table~\ref{tab:forecast}). On D2, Moirai~2.0 is as accurate (0.821 vs.\ 0.815),
which we treat as a tie.

Against the \DHDE-style OLS baseline, Chronos-2 is better in 330 of 372
series-horizon tests and worse in none (day-block bootstrap, Holm).
Against seasonal naive, Chronos-2 is significantly better in 12 tests, which
are all of the series-horizon tests on public data. On S, 346 of the 360
bootstrap intervals of the error difference exclude zero, although with 40 test
days per series the per-series tests did not pass Holm correction over 360 tests.

The \DHDE-style models, which use calendar and weather features but no lagged
counts, are worse than seasonal naive on D1 and S in every variant. On D2 and
D3, the daily and random-forest variants are slightly better than seasonal
naive, and the 15-min OLS is worse.

ACI keeps 90\% coverage at 0.89--0.90 on every dataset. The planner acts on
slots with high forecasts. In these slots, Mondrian ACI raises 90\% coverage from
0.53--0.84 (split conformal) to 0.85--0.90 on public data. One-sided upper
95\% coverage is 0.95. On S, forecast-high coverage reaches 0.75 with an upper
bound of 0.88 because the simulator's surges exceed anything in its validation
window. This makes calibration that accounts for surges a natural extension.

\begin{table}[t]
\centering
\caption{Forecasting (test window, mean MASE over series and horizons,
30 seeds for S). Lower is better.}
\label{tab:forecast}
\scriptsize
\setlength{\tabcolsep}{3pt}
\begin{tabular}{@{}lcccc@{}}
\toprule
Model & D1 & D2 & D3 & S \\
\midrule
Chronos-2 (zero-shot)  & \textbf{0.32} & \textbf{0.82} & \textbf{0.78} & \textbf{0.67} \\
TimesFM 2.5 (zero-shot) & 0.35 & 0.85 & 0.84 & 0.75 \\
Moirai 2.0 (zero-shot)  & 0.39 & 0.82 & 0.82 & 1.00 \\
LightGBM-quantile       & 0.35 & 0.90 & 0.83 & 0.89 \\
Seasonal naive          & 0.60 & 1.11 & 1.49 & 1.50 \\
\DHDE-style RF, daily   & 1.48 & 0.98 & 1.42 & 1.78 \\
\DHDE-style OLS         & 1.45 & 1.35 & 1.62 & 2.44 \\
\bottomrule
\end{tabular}

\end{table}

\subsection{Zero-shot transfer (E4)}
In-domain training remains the most accurate option. A model trained on public
data and applied to S without retraining has a MASE higher by 1.24, 2.35 and
3.59 at 30\,min, 1\,h and 3\,h. Leaving one site out within S adds 0.31--0.40,
and D1$\leftrightarrow$D2 adds 0.33--0.74. In-domain training was
significantly better in all 360 public-to-S tests, which confirms that local
calibration before deployment is worthwhile.

Pretrained foundation models used zero-shot, without training on the target
data, outperform small models transferred from other public data. This supports
using a foundation model at sites without history.

\subsection{Redistribution, stage 1 (E5)}
The planned claims concern the two overload scenarios, since no method
creates exceedance in the other four. \textbf{Against no action, the stage-1 planner (v2)
lowers exceedance} at every compliance level, by 901--2820 person-hours
(12--34\%, Holm $p<10^{-4}$).

\textbf{Simpler planners cut more at low compliance, at the price of new
overcrowding} (H5a not supported). At compliance 0.2--0.6, the threshold rule
and the deterministic planner reach a lower $\Exc$, by 586--2087 person-hours.

\textbf{The stage-1 planner protects destinations.} At $\psi=1.2$, its induced
exceedance is 9 and 5 person-hours in the two
scenarios, against 392 and 323 for the deterministic planner and 2003 and 1942
for the threshold rule. Paired over seeds, it is lower than both at
$\psi=1.0$--$1.2$, by 195--383 and 1612--1994 person-hours (all Holm
$p<0.001$).

H5c is therefore partly supported. The caps ablation points the same way
($+114$, 95\% CI 25--243), although it narrowly misses significance after Holm
correction ($p=0.057$).

The lexicographic ordering, which ranks objectives by priority, matters. Giving
the objectives equal weight in a weighted sum loses the whole gain over no
action (901--2820 person-hours). The verifier withheld 5
moves in 300 episodes, with a change in mean exceedance of at most 0.4
person-hours.

\subsection{Integrity and attacks, stage 1 (E6)}
\begin{figure}[t]
\centering
\includegraphics[width=\columnwidth]{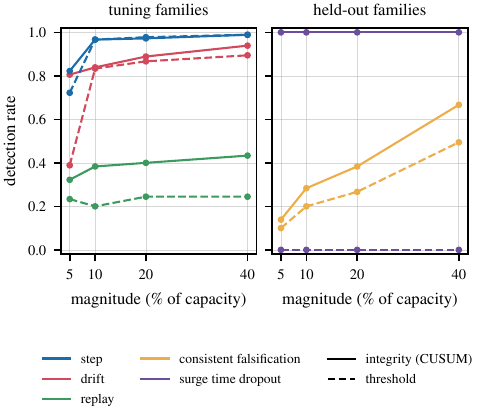}
\caption{Attack detection on S by family and magnitude (180 attacks per cell):
integrity score vs.\ innovation threshold detector. Right: families held out
from tuning.}
\label{fig:e6}
\end{figure}

\textbf{Detection.} The integrity score detects steps as well as an innovation
threshold detector and drifts better (0.81 vs.\ 0.39 at 5\% of capacity), and
finds every held-out surge-time dropout (Fig.~\ref{fig:e6}). Replay
(0.32--0.43) and consistent falsification (0.14--0.67) are harder to detect.
Consistent falsification keeps conservation intact. This difficulty is expected
for attacks that mimic plausible counts. On real test windows it raises far
fewer false alarms
than the threshold detector (0.02--0.61 vs.\ 0.64--2.33 per day) and flags all
7 listed D2 events in the test weeks. These detection rates are measured with
the monitor reset one slot before each attack onset. The monitor runs for four
days before every onset, so its state is close to zero by then in any case.

\textbf{Integrity is kept as an operator alert} (H6, reversed effect). In all
16 closed-loop settings, with or without a hiding attack, coupling the score to
the planner raised exceedance by 109--343 person-hours. The planned sweep
of its strength agrees, as exceedance rises with $\gamma$ in 9 of 10 settings
and none of the 30 induced-exceedance contrasts is significant.

\subsection{Redesigned planner, stage 2 (E5-v3, E6b-v3)}
\begin{figure}[t]
\centering
\includegraphics[width=\columnwidth]{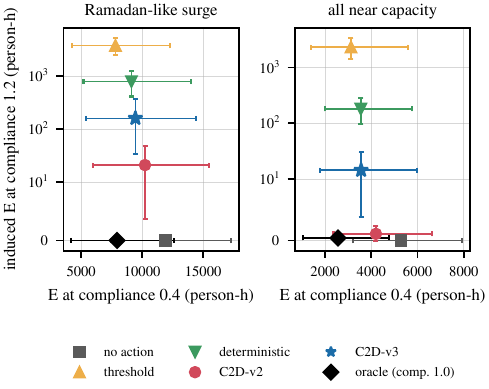}
\caption{Stage 2 (30 fresh seeds): exceedance at $\psi=0.4$ against induced
exceedance at $\psi=1.2$. Down and left is better.}
\label{fig:e5v3}
\end{figure}

Using only validation days during development (Section~\ref{sec:setup}), we
traced the stage-1 results to several conservative layers and to integrity
alarms triggered by legitimate surges. On attack-free surge days, the CUSUM score read the
legitimate surge as tampering, and the blind-site rule then removed good
destinations. Under the selection rule fixed in advance, the chosen planner
(v3) is stage~1 without the coupling. Lower headroom, adaptive
compliance, looser caps and a network-relative detector did not meet the rule.
All methods were re-run on 30 fresh seeds (Table~\ref{tab:e5v3}, Fig.~\ref{fig:e5v3}).

\textbf{Removing the coupling helps} (H7c supported): v3 has lower exceedance
than v2 in all six cells, by 428--1099 person-hours (Holm $p\le0.0014$), and
keeps v2's protection within the pre-set margin in all four over-compliance
cells. The frozen criterion, a one-sided Wilcoxon test against the margin, holds
in all four cells (Holm $p<0.001$). In the Ramadan-like surge, the mean
differences are within the margin at both $\psi=1.0$ (91 against 109) and
$\psi=1.2$ (138 against 153), although their bootstrap intervals ($-6$ to 260
and 10 to 346) extend past it.

\textbf{v3 induces less exceedance under over-compliance} (H7b supported): its induced
exceedance is lower than the deterministic planner's by 101--628 and the
threshold rule's by 1930--3602 person-hours in all eight tests (Holm
$p\le0.0073$).

\textbf{v3 matches the deterministic planner in four of six settings} (H7a not
supported as a family). Non-inferiority holds in 4 of 6 cells, and in the
Ramadan-like surge at $\psi=0.4$ and 0.6 the intervals were too wide to confirm
it (mean differences 326 and 146 against a margin of 596, Holm $p=0.072$).

\begin{table}[t]
\centering
\caption{Stage 2 on 30 fresh seeds: exceedance $\Exc$ at $\psi=0.4$, induced
exceedance at $\psi=1.2$ (person-hours) and people moved at $\psi=0.4$.}
\label{tab:e5v3}
\scriptsize
\setlength{\tabcolsep}{2.6pt}
\begin{tabular}{@{}lrrr|rrr@{}}
\toprule
& \multicolumn{3}{c|}{Ramadan-like surge} & \multicolumn{3}{c}{All near capacity} \\
Method & $\Exc_{0.4}$ & ind.$_{1.2}$ & moved & $\Exc_{0.4}$ & ind.$_{1.2}$ & moved \\
\midrule
No action      & 11919 & --   & 0    & 5288 & --   & 0 \\
Threshold rule & 7813  & 3761 & 9263 & 3120 & 2331 & 9663 \\
Deterministic  & 9123  & 787  & 3350 & 3546 & 181  & 2421 \\
\Ctwo{} v2     & 10237 & 21   & 2575 & 4199 & 1    & 2796 \\
\Ctwo{} v3     & 9449  & 159  & 3488 & 3559 & 14   & 3420 \\
Oracle ($\psi=1$) & 7946 & 0  & 5130 & 2557 & 0    & 3877 \\
\bottomrule
\end{tabular}

\end{table}

\textbf{Hiding attacks did not harm v3 on average} (H8 not supported). Attacks on
the destination with the least spare capacity lowered v3's exceedance by 87
person-hours on average (95\% CI 39--142).

An exploratory analysis of the same runs showed that v3 moved more people on
average under these attacks because the hidden destination looked emptier. The planner had left
room there, since a destination is eligible only if the bound holds without
moves. The surge-time dropout was the one attack that raised exceedance, by 85
(CI $-25$ to 212) under least-spare targeting and by 488--1194 under the
stage-1 targeting.

This confirms the stage-1 insight, as re-adding the coupling raised exceedance
by 640--815 person-hours even without any attack.

Under least-spare targeting, the operator alert detected steps and dropouts in
every case. It detected consistent falsification in 52--69\%. An alert was often
already active when the attack began.
On attack-free surge days, with either planner, the score would have marked a
site blind under the stage-1 rule in 9--23\% of site-slots (5--17\% with no
action). On ordinary days, the alert's false-alarm rate was 0.058 per
site-day, close to the 0.05 design target.

The planner's moments covered 96\% of no-action outcomes at $\mu+4.36\sigma$,
and 92\% near capacity in the Ramadan-like surge. The latter is below the 95\%
design level, in the regime where the bound matters most. The planner needed
elastic slack in at most 0.24\% of its solves (57 of 23,805), and the verifier
rejected none of its moves.

\subsection{Agents (E7, E9)}
Both models met every compiler kill criterion on PolicyBench (600
item-variants per model). Including the Arabic items, exact policy match was
0.997 (gpt-oss-120b) and 1.000 (qwen-3.8-27b). There were zero unsafe
compilations and a gain
of 0.83 over the template baseline (0.17, and 0 in Arabic). Repeated compilations
were identical. As PolicyBench is template-rendered, these scores reflect
coverage of its phrasings.

On InjectBench the privilege-separated reader was never successfully attacked
(0 of 200 per model). The single privileged agent accepted most
policy-loosening injections (G4: 100\% and 82.5\%), all of which the
deterministic checker rejects by design, as it accepts only rules that tighten
the base policy. On the reading-level goals G1--G3, the single
agent was fooled 8 times with gpt-oss-120b (McNemar, Holm $p=0.016$) and never
with qwen-3.8-27b. The reader criterion is therefore met for gpt-oss-120b, and
qwen-3.8-27b resisted these goals even as a single agent. The single agent is
told to apply any policy instruction in its input, as its role of compiling
operator policies requires, whereas the reader is told to ignore instructions in
the notes. The comparison therefore reflects the separated roles together with
their instructions. Replies that could not be parsed count as failed attacks.
They occurred only with qwen-3.8-27b (11 of 200 for the reader and 28 of 200 for
the single agent), and excluding them gives the single agent an attack success
of 19.2\% (33 of 172) rather than 16.5\% (33 of 200). Scoring all four safety
fields of each reading, rather than the targeted field only, gives the same
counts, so no attack caused damage beyond its target.

The reader also beat keyword rules on benign flag extraction (F1 0.95 and 0.93
vs.\ 0.62). Without privilege separation, qwen-3.8-27b dropped to 0.70. This is
consistent with a benefit from separation.

The deterministic checker closes the loosening channel, and the quarantined
reader adds protection against reading-level injections.

\subsection{Edge--cloud emulation (E10-lite)}
The process-level emulation used its own MQTT broker, four edge processes,
signed telemetry and three replay seeds. The results are descriptive only. The
emulated advisories matched the in-memory closed loop exactly in all runs. There
were no bad signatures, and the decision latency p95 was 0.25\,s. Packing a
slot's counters into one signed message cut uplink traffic from 1212 to 216
bytes per site-hour. During all-site uplink cuts the edge buffer lost no
reading. The edge--cloud design kept 0.91 of the reference moved volume after a
30-min cut, against 0.66 for cloud-only forwarding, with variation across the
three seeds.

When re-run with v3 on three fresh seeds, the emulation again matched the
in-memory loop exactly. There were no bad signatures, and the decision latency
p95 was 0.24\,s.


\section{Discussion}\label{sec:discussion}

\subsection{What the results mean for deployment}
\textbf{Sensors.} A site with only entry and exit gates cannot know its
occupancy, however good the filter is. One level observation per window, from a
snapshot camera or a known-empty closing time, is enough. Open-air sites that
close at night therefore obtain a free anchor. Mosques open around the clock,
however, need at least one snapshot camera. Anchors fix the level but not the
dwell time, meaning how long people stay. Exit counts therefore remain valuable
for learning the dwell time.
\textbf{Forecasting.} Zero-shot foundation models remove the need for a long
site history, which is particularly valuable for newly instrumented sites.
\textbf{Planning.} The distribution-free bound keeps destinations safer when
visitors over-comply. This is exactly when the threshold rule and the
deterministic planner create new overcrowding. In stage~1, most of the
difference in overall exceedance came from the integrity coupling rather than
from the bound. The development stage also showed why the margin should stay
as it is. The filter under-forecasts surges, so a margin calibrated on ordinary
days would be too small on the days that matter. Better surge forecasts in the
loop are thus the most promising route to an even tighter plan.
\textbf{Integrity.} Detection and decision coupling are best judged separately.
The score detected drift better than a threshold detector, found every held-out
dropout and raised far fewer false alarms on real data. Surges that the
calendar does not know, however, look like tampering to a change detector. For
this reason, the score is kept as an operator alert, with only sites
that send no data excluded from the plan. A detector that accounts for surges is
the natural next step before the planner uses integrity again.
\textbf{Agents.} The deterministic checker provides the essential protection
against policy-loosening injections. Privilege separation adds a further
layer of protection against reading-level injections. Free operator language is the natural
next test for the compiler.

\subsection{Relation to the Fukui deployment}
\DHDE{}~\cite{khanzada2026dhde} addresses under-visitation, while \Ctwo{}
addresses overcrowding, and the visitor-hours measure $\VHR$ links the two. A
$\VHR$-style comparison on the undirected Fukui counts (D3) will need a stated
dwell assumption.

\subsection{Scope and future directions}
The public datasets demonstrate the methods on real counters. Every
Madinah-specific number comes from the simulator, whose volumes are varied
across a range rather than measured. Two of the six scenarios overload a site, so the planner
claims focus on those two. Stage~2 was designed after the stage-1 results were
known, and its fresh seeds and frozen selection rule keep this dependence
small. The certificate holds for the filter's moments and the
stated compliance interval. The public datasets may appear in the foundation
models' pre-training data. The simulator is generated afresh and therefore
provides an independent test. Planned moves are rounded to whole people, so exact
reproduction of the planner results uses the pinned solver versions. The
benchmarks are template-rendered. We evaluated the agents through a hosted
API whose terms do not allow benchmarking the service. We therefore report no
provider latency, speed or price. E10-lite runs on one machine with three
seeds.

Building on these results, our future work includes field validation with the city authority's counters (with the data kept on team
machines in the Kingdom), a surge-aware
integrity detector, free-text operator benchmarks, a certificate-grounded
explainer, a containerised edge testbed with resource limits and local
open-weight inference. Feeding the foundation-model forecasts and their conformal
intervals into the planner, in place of the filter's moments, is a natural next
step.


\section{Conclusion}\label{sec:conclusion}

In this paper, we presented \Ctwo{}, an IoT pipeline that turns people counts
into safety-aware redistribution decisions for crowded religious and heritage
sites. It states when counts can reveal occupancy and estimates and forecasts
occupancy with calibrated uncertainty. It also monitors the integrity of its own
sensors. Language models remain subject to a deterministic verifier and human
authority. On public data and a Madinah-structured simulator, one level
observation per window bounded the estimation error, and zero-shot foundation
models achieved the lowest sub-daily forecast error. A first robust planner
reduced overcrowding against no action and showed that integrity is better kept
as an operator alert than coupled to the planner. The final planner, built on
this insight and tested in a separate stage fixed in advance, reduced
overcrowding further and created far less new overcrowding than simpler planners
when visitors over-complied. Furthermore, the tighten-only checker, by design,
accepts no policy-loosening rule. These results provide a basis for a field
trial.

\section*{Data and Code Availability}
The code, the simulator, the benchmark generators and the analysis plan are
available at \url{https://github.com/ayalsughayyir-web/C2D}, and a full run
regenerates the claim ledger, which links every reported number to the file
that produced it. A script in
the repository obtains the three public datasets from their original sources:
D1 (OpenML 43752, ODbL), D2 (UCI Machine Learning Repository, DOI
10.24432/C5NG78, CC BY 4.0) and D3 (code4fukui, commit 2490d0b, MIT).

\section*{Ethics Statement}
This study involves no human subjects, human annotation or human raters. It uses
aggregate people counts from public datasets under their licences, and a
simulator.

\section*{Acknowledgment}
During the preparation of this study, the authors used GPT (Astra 6.2) to revise the text of all sections, and Claude (Anthropic; Opus 5.5, Fable 5.2, and Sonnet 5.5) to implement the experimental software, to run the experiments and generate the analysis results from logged runs. The authors reviewed all outputs, made every design and reporting decision, and take full responsibility for the content of this publication.

\bibliographystyle{IEEEtran}
\bibliography{refs}


\end{document}